\documentclass[aps, pre,amsmath,amssymb,
reprint,
]{revtex4-2}

\usepackage{graphicx}
\usepackage{bm}

\newcommand{\ion}{\mathrm{i}}
\newcommand{\eon}{\mathrm{e}}
\newcommand{\Da}{D_\alpha}
\newcommand{\Di}{D_\ion}

\newcommand{\da}{d_\alpha}
\newcommand{\de}{d_\eon}
\newcommand{\di}{d_\ion}
\newcommand{\dha}{\hat{d}_\alpha}
\newcommand{\fa}{f_\alpha}
\newcommand{\qa}{q_\alpha}
\newcommand{\na}{n_\alpha}
\newcommand{\ja}{j_{\alpha y}}
\newcommand{\Aa}{A_\alpha}
\newcommand{\Aap}{a_\alpha}
\newcommand{\pa}{p_\alpha}
\newcommand{\pae}{p_\eon}
\newcommand{\pai}{p_\ion}
\newcommand{\const}{\textrm{const}}
\DeclareMathOperator{\erf}{erf}
\DeclareMathOperator{\sign}{sign}

\begin{document}

\title{Analytical model of magnetopause-type multispecies current sheets with smooth momentum and arbitrary energy distributions of particles}

\author{A. A. Nechaev}
\email{a.nechaev@ipfran.ru}
\author{Vl. V. Kocharovsky}
\affiliation{A.V.~Gaponov-Grekhov Institute of Applied Physics, Russian Academy of Sciences, Nizhny Novgorod, 603950, Russia}

\begin{abstract}
We present an analytical model of a one-dimensional current sheet describing a wide class of magnetopauses in a multispecies collisionless plasma. The model is defined by the distribution functions of particle species depending on the particle motion invariants, namely, the energy and one Cartesian projection of the generalized momentum. For each particle species, the normalized distribution function is equal to the product of an arbitrary function of particle energy and a transition factor determined by the error function of the generalized momentum. The spatial structure of the sheet doesn't depend qualitatively on the particle energy distributions and can be varied by changing the value of the current of each species, its spatial position, and the effective width incorporated into the error function. For a Maxwellian energy distribution, the current sheet model can be made strictly electroneutral by setting equal spatial scales for the electron and ion densities.
\end{abstract}

\maketitle

\section{Introduction}
\label{sec:intro}

In the theory of collisionless plasma, a stationary (equilibrium) transition layer with a nonvanishing planar magnetic field and a distributed electrical current, flowing along a boundary between two regions of differently magnetized plasma, is what could be called a magnetopause in the most general sense.
Despite significant amount of literature devoted to (semi-)analytical description of Harris-type current sheets, in which one projection of magnetic field changes sign (see, e.g., \cite{Harris1962, Zelenyi2016, Allanson2017, Neukirch2020, Tsareva2023, Vasko2026}), currently there is no analytical models of a magnetopause with smooth distributions of particle momenta and an arbitrary distributions of particle energies (cf.~\cite{Grad1961, Morozov1961, Sigov1964, Echim2005}).

At the same time, the presence of non-Maxwellian particle populations in the current sheets of different nature, including the magnetopauses of planets, those at the boundaries of magnetic clouds in the solar wind, and the heliopause, as well as their complex, embedded structure with countercurrents, is confirmed by numerous satellite observations~\cite{Livadiotis2017, Burch2016, Burlaga2019, Tang2019, Dunlop2008, Louarn2004, Norgren2018, Haaland2019, Sergis2013}.
Suitable analytical models with no electric field, but taking into account arbitrary energy distributions and multispecies current structure, have been developed in the series of our papers~\cite{Kocharovsky2016, Kocharovsky2019, Nechaev2023_JETPL, Nechaev2025}. However, the proposed distribution function (DF) of a species contains a phase-space discontinuity, i.e., the Heaviside step function of a generalized momentum's component. This is not only prone to instability (albeit weak, if appearing at all, as seen from the kinetic simulations \cite{Nechaev2025}), but also binds the spatial scale of a species's charge density rigidly with the particle gyroradius. That makes electron--ion current sheets locally charged (at realistic effective temperatures), requiring the presence of compensating cold particle populations to maintain self-consistency of the model.

In this Letter we develop a notable generalization of our previous magnetopause models with multiple particle species and their arbitrary energy distributions. Substituting the discontinous step function of the generalized momentum with a smooth one, and incorporating an additional parameter of scale into it, allows us, in turn, to control the spatial scale of a species's charge density (similar to what is done in the Harris-type sheets~\cite{Kocharovsky2016}). In the case of Maxwellian energy distributions, this enables strict charge compensation even for species of significantly different particle mass. For other energy distributions the presence of additional parameters can be leveraged to numerically minimize local charge imbalance.

\section{General analytical model}
\label{sec:model}

\begin{figure}[b]
	\includegraphics[width=0.41\textwidth]{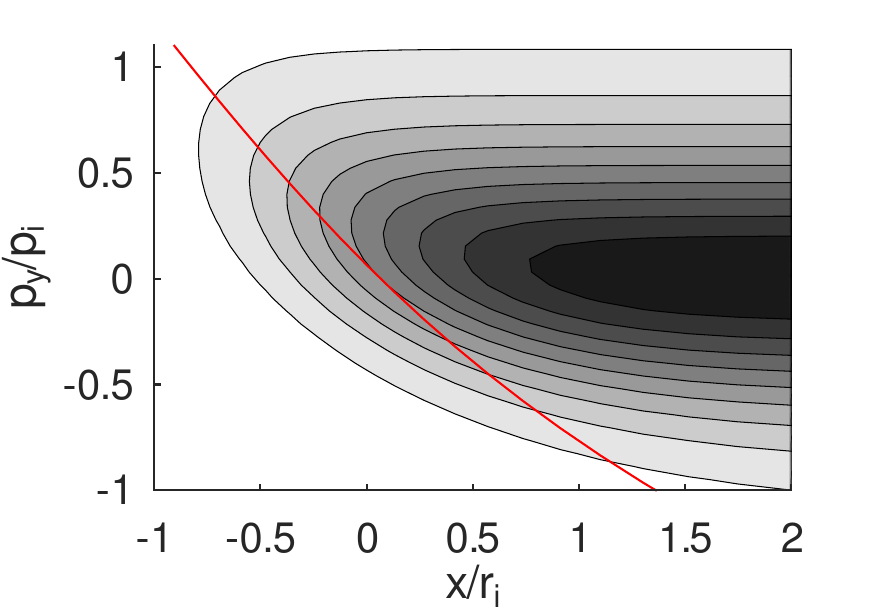}
	\caption{
	Typical distribution of a proton species, given by Eq.~(\ref{eq:DF}) and normalized on its maximum, in the plane $x p_y$. 
	Protons have a kappa energy distribution $F(p)$ given by Eq.~(\ref{eq:kappa}) with $\kappa = 3$ and a thermal momentum $\pai$.
	Red line shows the vector potential $-A_y(x) q_\ion/(\pai c)$. Parameter $\Di = 0.7 \pai$ controls the amount of particles below the red line; for $\Di = 0$ there would be none.
	Coordinate $x$ is normalized on the thermal proton gyroradius in the field $B_z(0)$.
	}
\label{fig:1}
\end{figure}

Consider a one-dimensional (1D) current sheet, in which all physical quantities depend only on a Cartesian coordinate $x$, while the magnetic field and current density are parallel to axes $z$ and $y$, respectively: $\vec{B} \parallel \vec{z}_0$, $\vec{j} \parallel \vec{y}_0$. Correspondingly, we choose one projection of the vector potential, $A_y(x)$, and write Ampere's law as follows:
\begin{gather}
	j_y = -\frac{c}{4\pi} \frac{d B_z}{dx}, \ B_z = \frac{d A_y}{dx} .
\label{eq:potentials}
\end{gather}
Following the procedure described in our previous works~\cite{Kocharovsky2016, Kocharovsky2019}, we seek for the solution to the stationary Vlasov--Maxwell equations in the form of a DF depending only on particle motion invariants. In the 1D case outlined these can be the energy, defined by the momentum value $p$, and the $y$ projection of the generalized momentum $p_y + q A_y / c$, where $q$ is the particle charge, $c$ the speed of light in vacuum.
Namely, we take the DFs of plasmas species, denoted by $\alpha$ and creating electrical currents in the same direction, in the form: 
\begin{equation}
	\fa(p, p_y \pm \frac{|\qa|}{c} A_y) = N_\alpha  F_\alpha(p) \, \frac{1}{2}\left( 1 + \erf\frac{\Aa \pm p_y}{\Da} \right) ,
\label{eq:DF}
\end{equation} 
where $\Aa = |\qa| A_y / c$, the sign $\pm$ matches the charge, and $\Da$ determines the scale of the smooth step function. 
As a minimal example, below we consider only two plasma species, protons and electrons, $\alpha = \ion$ and $\eon$.
(For the extension of the model to countercurrents see Section~\ref{sec:concl}.)
In the region of space where $\Aa \to +\infty$, the DF of the corresponding species is momentum-isotropic, $\fa = N_\alpha  F_\alpha(p)$, hence, the constant $N_\alpha > 0$ and the arbitrary multiplier $F_\alpha(p) > 0$ can be seen as the number density and particle energy distribution in that region, respectively. 
A typical DF in a constructed sheet model is shown in Fig.~\ref{fig:1}.

The number and current density of a species as functions of the vector potential $\Aa$ are found by integrating Eq.~(\ref{eq:DF}) over momentum space as $\na(A_y) = \int\! \fa \,d^3\vec{p}$ and $\ja(A_y) =  \int\! \qa v_y \fa \,d^3\vec{p}$, respectively, which is most conveniently done in spherical coordinates. Their derivatives can be written by differentiating integrals as
\begin{gather}
	\frac{d j_{y}}{d A}(A) = \frac{2 \sqrt{\pi} |q| N}{m D} \int\limits_0^\infty \! dp \, \frac{p}{\gamma} F(p) \int\limits_{-p}^{p} \! (\mp p_y) e^{-\frac{(A \mp p_y)^2}{D^2}} \, d p_y 
	\nonumber \\ 
	= \int\limits_0^\infty \! dp \dotsc \int\limits_{0}^{p} \! p_y e^{-\frac{p_y^2 + A^2}{D^2}} (- 2) \sinh\frac{2 A p_y}{D^2} \, d p_y \, ,
\label{eq:jDer}
	\\
	\frac{d n}{d A}(A) = \pi N \int\limits_0^\infty \! p F(p) \left[ \erf \frac{A+p}{D} - \erf \frac{A-p}{D}\right] d p \, ,
\label{eq:nDer}
\end{gather}
where $\gamma(p)$ is the Lorentz factor and we omit index $\alpha$ for brevity.
Examination of the integrands in Eqs.~(\ref{eq:jDer}),~(\ref{eq:nDer}) shows that, regardless of the energy distribution $F_\alpha(p)$, the number density of a species is monotonic, $d\na/dA > 0$, and its current density has a single maximum at $\Aa = 0$, since $\sign (d \ja / d \Aa) = -\sign(\Aa)$.
From Eq.~(\ref{eq:DF}) it is also evident that $\na(\Aa \to -\infty) \to 0$, $\na(\Aa \to +\infty) \to N_\alpha$, and $\ja(\Aa \to \pm\infty) \to 0$.

\begin{figure}[b]
	\includegraphics[width=0.27\textwidth,trim={0 0 0 1cm},clip]{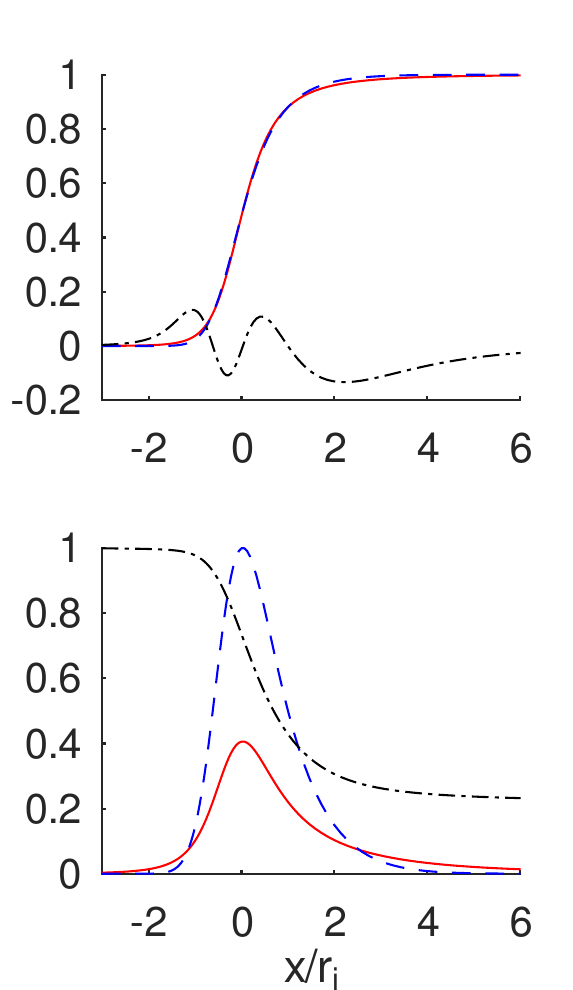}
	\caption{
		(Top) spatial profiles of the (blue) electron and (red) proton number densities, $n_\eon(x)/N_\eon$ and $n_\ion(x)/N_\eon$, (black) their difference $10(n_\ion - n_\eon)/N_\eon$,
		(bottom) their current densities, $j_{\eon y}(x)/j_{\eon y}(0)$ and $j_{\ion y}(x)/j_{\eon y}(0)$, and (black) magnetic field $B_z(x)/B_z(-\infty)$.
		Particles have kappa energy distributions given by Eq.~(\ref{eq:kappa}) with $\kappa = 3$ and thermal momenta ratio $\pai/\pae \approx 30$.
		Parameters $N_\eon = N_\ion$, $D_\ion = 0.1 \pai$ and $D_\eon \approx 27 \pae$ ensure charge neutralization with a $1.5$\% accuracy.
		Coordinate $x$ is normalized on the thermal proton gyroradius in the field $B_z(0)$.
		Normalized parameter $P_0 = 1.1$ (see the text).
	}
	\label{fig:2}
\end{figure}

Thereby, the DF given by Eq.~(\ref{eq:DF}) defines a current sheet of the same qualitative structure as those in the Heaviside case~\cite{Nechaev2023_JETPL, Nechaev2025} of $f_\alpha = N_\alpha F_\alpha(p) H(\Aa \pm p_y)$, where $H$ is the Heaviside step function. 
In fact, this holds true, if $\erf(\xi)$ in Eq.~(\ref{eq:DF}) is substituted by any similar smooth step function $h(\xi)$, i.e., increasing, bounded, antisymmetrical, and satisfying $|\xi_2| \geq |\xi_1| \Rightarrow h'(\xi_2) \leq h'(\xi_1)$, where dashes stand for derivatives.
Typical profiles of the current and number densities are shown in Fig.~\ref{fig:2}.

The first moment of the Vlasov equation for a stationary neutral 1D current structure, $d P_\alpha / dx = j_{\alpha y} B_z /c$, yields the pressure balance condition
\begin{equation}
	\frac{B_z^2}{8 \pi} + P_{xx}(A_y) = P_0 + P_{xx}(0) \equiv \const ,
\label{eq:pressBalance}
\end{equation}
where $P_{xx} = \sum_\alpha P_\alpha$, and also the expression
\begin{equation}
	\frac{d P_\alpha}{d A_y} = \frac{j_{\alpha y}}{c} \,, 
\label{eq:Pa}
\end{equation}
which follows from the relation $d/dx = B_z(A_y) \, d / dA_y$. 
Here $P_\alpha =  \int\! p_x v_x \fa \,d^3\vec{p}$ is the $xx$-element of the partial pressure tensor and $P_0 = (8 \pi)^{-1} B_z^2(0)$ is a free parameter of the model, related to the value of magnetic field at the point where the vector potential is zero.

Finally, the spatial profile of the vector potential $A_y(x)$ is obtained from the integral
\begin{equation}
	x(A_y) = \int\limits_0^{A_y} \! \frac{dA'}{B_z(A')} \,,
\label{eq:xAy}
\end{equation}
where the constant of integration is chosen such that $A_y(x = 0) = 0$ and the magnetic field can be expressed from Eq.~(\ref{eq:pressBalance}) as
\begin{equation}
	B_z(A_y) = (8 \pi)^{1/2} \left[ P_0 + P_{xx}(0) - P_{xx}(A_y) \right]^{1/2} .
\label{eq:B}
\end{equation}
(Note that Eqs.~(\ref{eq:potentials}), (\ref{eq:Pa})--(\ref{eq:B}) are analogous to the equations of motion in a 1D potential~\cite{Kocharovsky2016}.)
To construct a magnetopause-type current sheet, we set the parameter $P_0 > \max P_{xx}(A_y) - P_{xx}(0)$, so that the quantity in square brackets is positive. This means that the magnetic field doesn't have zeros and is of definite sign; accordingly, we have chosen a positive branch of the square root in Eq.~(\ref{eq:B}). Furthermore, the dependence $x(A_y)$ is monotonic and invertible, thus completing the model given by Eqs.~(\ref{eq:jDer}), (\ref{eq:nDer}), (\ref{eq:B}).
The parameter $P_0$ can also be chosen equal to a local maximum of $P_{xx}(A_y) - P_{xx}(0)$ or its asymptotic value at $A_y \to \pm \infty$. In both cases~\cite{Kocharovsky2019} the field $B_z(x)$ approaches zero only at infinity, $x \to \pm \infty$.

In practice, after the expressions for the current densities $\ja(A_y)$ are found by integrating DFs over momenta, we use Eq.~(\ref{eq:Pa}) to obtain the pressure and choose the parameter $P_0$. Then numerical integration in Eq.~(\ref{eq:xAy}), with the magnetic field from Eq.~(\ref{eq:B}) inserted, retrieves the dependence $x(A_y)$.
Let us now proceed to examples.

\section{Maxwellian and kappa energy distributions}
\label{sec:prof}
 
If the energy distribution of particles is given by a nonrelativistic Maxwellian, $F_\alpha(p) = \pi^{-3/2}\pa^{-3} \exp\left( -p^2/\pa^2 \right)$, the integration of Eq.~(\ref{eq:DF}) over momentum space for the number and current densities is easily done:
\begin{gather}
	\na (\Aap) = \frac{N_\alpha}{2} + \frac{N_\alpha}{2} \erf \frac{\Aap}{(\da^2 + 1)^{1/2}} \,,
\label{eq:nMaxw}
	\\
	\ja (\Aap) = \frac{|q_\alpha| N_\alpha \pa}{2 \pi^{1/2} m_\alpha} \frac{1}{\left(\da^2 + 1\right)^{1/2}} \exp\left( -\frac{\Aap^2}{\da^2 + 1} \right) \!,
\label{eq:jMaxw}
\end{gather}
where $\Aap = \Aa/\pa$, $\da = \Da/\pa$. When $\da = 0$, these expressions coincide with the ones for the Heaviside case~\cite{Kocharovsky2019, Nechaev2023_JETPL, Nechaev2025} and the spatial scale of a species's number density is determined by the factor $\Aap(x) \propto |\qa|/\pa$ in Eq.~(\ref{eq:nMaxw}). This makes local neutralization of electron charge impossible at reasonable effective temperatures, except by positrons.
By choosing the scale parameters $\da$ of the step function, such that $q_\eon^{-2} \pae^2 (\de^2 + 1) = q_\ion^{-2} \pai^2 (\di^2 + 1)$, one can make the number densities of electrons and, e.g., protons match exactly, so that the charge density is strictly zero (provided, of course, $N_\eon = N_\ion$).  
This choice implies $j_{\eon y}(x) / j_{\ion y}(x) \equiv m_\ion \pae^2 / (m_\eon \pai^2)$. 

For a nonrelativistic kappa energy distribution with parameter $\kappa > 3/2$, 
\begin{equation}
	F_\alpha(p) = \frac{M_\kappa}{\pi^{3/2} \pa^3} \left( 1 + \frac{p^2}{(\kappa-3/2) \pa^2} \right)^{-\kappa-1} ,
\label{eq:kappa}
\end{equation}
where $M_\kappa = (\kappa-3/2)^{-3/2} \Gamma(\kappa+1)/\Gamma(\kappa-1/2)$, we couldn't find the integrals in Eqs.~(\ref{eq:jDer}),~(\ref{eq:nDer}) analytically. Although they are easily calculated numerically, let us obtain a more convenient form for analysis. Inserting an obvious identity 
\begin{equation*}
	(1 + p^2 )^{-\kappa-1} =  \int\limits_0^\infty\! \frac{\xi^{\kappa} e^{-\xi}}{\Gamma(\kappa+1)} e^{ -\xi p^2} d\xi \,,
\end{equation*}
pointed out in Ref.~\onlinecite{Beck2003}, into Eq.~(\ref{eq:nDer}) after proper normalization of the variables reduces the problem of integration over momentum to the Maxwellian case.
Thus, the number density can be expressed by analogy with Eq.~(\ref{eq:nMaxw}):
\begin{equation}
	\na(\Aa) = \frac{N_\alpha}{2} + \frac{N_\alpha}{2} \int\limits_0^\infty\! \frac{\xi^{\kappa-3/2} e^{-\xi}}{\Gamma(\kappa - \frac{1}{2})}  \erf \frac{\hat{a}_\alpha }{[\dha^2 + \xi^{-1}]^{1/2}} \, d\xi \,,
\label{eq:nkappa}
\end{equation}
where $\hat{a}_\alpha = (\kappa-3/2)^{-1/2} \Aa$, $\dha = (\kappa-3/2)^{-1/2} \da$. (In the Maxwellian limit, $\kappa \to \infty$, Eq.~(\ref{eq:nMaxw}) can be recovered using Laplace's method.)

It seems that for a finite parameter $\kappa$ the spatial scales of electron and ion number densities can't be made exactly equal. However, in the example of an electron--proton current sheet shown in Fig.~\ref{fig:2}, a simple numerical optimization procedure yields neutralization as good as $1.5$\% in terms of the maximum charge density (Fig.~\ref{fig:2}, top panel). 
In this case the parameter $\kappa = 3$ for both electrons and protons, the ratio of their thermal momenta $\pai /\pae \approx 30$, and parameters $N_\eon = N_\ion$. 
We set the value $\di = 0.1$, then search for $\de$ minimizing the quantity $\int \! |n_\eon - n_\ion| \, dA_y$, where the number densities are found numerically via Eq.~(\ref{eq:nkappa}) and integration is carried out over a large interval $[0,A_*]$ with $A_* = 5 \pai$, so that $\na(A_*) \approx N_{\eon,\ion}$. This delivers the optimal value $d_\eon \approx 27$.
(To compare, in the Maxwellian case, when neutralization is assured, the same procedure results in the charge density $<10^{-9} N_\eon$.)
Finally, we choose the parameter $P_0 = 1.1$, in the units of $\max P_{xx}(A_y) - P_{xx}(0)$, to determine the magnetic field and obtain the dependence $A_y(x)$ for plotting spatial profiles in Fig.~\ref{fig:2}.

Note that the integrand in Eq.~(\ref{eq:nkappa}) for $\xi \ll \kappa-3/2$ is small compared to its maximum, so for $\da^2 \gg 1$ we can neglect $\xi^{-1}$, retrieving the Maxwellian result, Eq.~(\ref{eq:nMaxw}), even for a small parameter $\kappa$. Thus, setting a larger parameter $\di = 1 \div 3$ in our example results in the optimal value $\de \approx 40 \div 100$ and a compensation accuracy of about $10^{-3} \div 10^{-4}$.

\section{Model's extensions and conclusion}
\label{sec:concl}

To sum up, an advanced analytical model of a magnetopause, i.e., a distributed current sheet separating two regions of multispecies collisionless plasma with different magnetic field values and no electric field has been developed. 
A distribution function of a species is taken in the form of an arbitrary isotropic function of particle energy multiplied by the smooth step function of the generalized momentum's projection orthogonal to the magnetic field. This step function is principally given by the error function $\erf(...)$ and incorporates a scale $\Da$ specific to each species. 

We show that a particular choice of energy distributions in the model (Maxwellian, kappa, etc.) determines quantitative parameters of a resulting current sheet, such as the spatial scales of number and current densities, but doesn't affect its structure, i.e., the qualitative form of their profiles. 

The scale parameters $\Da$ of the step functions provide additional control over the spatial scales of physical quantities.
For the Maxwellian energy distributions a multispecies current sheet can be made strictly electroneutral, hence self-consistent, by setting equal spatial scales of charged particle densities. 
For other energy distributions the parameters $\Da$ can be optimized numerically to achieve approximate neutralization with an accuracy of several percent, as we show by the example of kappa-distributed electrons and protons with parameter $\kappa = 3$.
Complete neutralization can be ensured, as in our previous models with the discontinuous step function~\cite{Kocharovsky2019, Nechaev2023_JETPL, Nechaev2025}, by the addition of a small fraction of cold electrons and ions with momentum-isotropic distributions that do not contribute to the total electric current. 

The presented model admits all extensions outlined in \cite{Kocharovsky2019, Nechaev2023_JETPL}. First, the vector potential in the DF, Eq.~(\ref{eq:DF}), can be shifted by a constant $A_{\alpha 0}$ specific for each species, $\Aa = |\qa| A_y / c - A_{\alpha 0}$. According to Section~\ref{sec:model}, this shifts the maxima of current density profiles $\ja(A_y(x))$ relative to each other in space. 
Second, setting a negative scale parameter $\Da$ changes the sign of the corresponding current density. All this enables models with multiple countercurrents of different species, occupying layers of different thickness and spaced apart from each other, as well as different energy distributions of those species. This, in turn, allow for multiple nonmonotonic changes of the magnetic field value inside this complex magnetopause.
Finally, a superposition of DFs that depend on orthogonal projections of the generalized momentum, $\fa^{(y)}(p, p_y + \qa A_y/c) + \fa^{(z)}(p, p_y + \qa A_z/c)$, can be shown to yield separate, independent Eqs.~(\ref{eq:pressBalance})--(\ref{eq:xAy}) for the field projections $B_{z,y}(x)$, and so a current sheet with the shear of magnetic field lines \cite{Kocharovsky2016, Nechaev2023_JETPL}. 

The proposed model makes it possible to interpret the data of modern satellite observations of quasi-stationary multiscale current sheets at the Earth's magnetopause, magnetic clouds in the solar wind, high coronal magnetic structures, etc. The model may be useful for the analysis of the fine structure of these and other current sheets, with an account for various energies, densities, and localization scales of the observed suprathermal, non-Maxwellian particle populations.

\begin{acknowledgments}
	The work was supported by the RSF grant No.~24-12-00457.
\end{acknowledgments}

\bibliography{bibliography}

\clearpage

\end{document}